\documentclass[12pt]{article}
\usepackage{graphicx}
\usepackage{amssymb}
\usepackage{amsmath}
\usepackage{amsfonts}
\usepackage{amsthm}
\usepackage{accents}
\usepackage[english]{babel}
\usepackage[latin1,ansinew]{inputenc}
\usepackage{a4wide}
\usepackage{tikz}
\usepackage{color}
\newcommand{\be}{\begin{eqnarray}}
\newcommand{\ee}{\end{eqnarray}}
\newtheorem{theo}{Theorem}%[section]

\newtheorem{lemma}{Lemma}

\newcommand{\R}{\mathbb R}

\newcommand{\I}{\mathbb I}

\newcommand{\rot}{}%{\textcolor{red}}
\newcommand{\blu}{}%{\textcolor{blue}}

\begin{document}
\date{November 29, 2026}

\title{A (Too) Simple Recap of Ruggeri's First\\ Hyperbolized Navier-Stokes-Fourier Equations }
\author{Heinrich Freist\"uhler\thanks{Department of Mathematics, University of Konstanz, 78457 Konstanz, Germany}}
\maketitle
\begin{abstract}
Ruggeri's hyperbolic relaxed Navier-Stokes-Fourier system was the ignition spark 
for the development of Rational Extended Thermodynamics.   
In the present elementary didactical note that closely follows parts of his original 1983
paper, we contrast, at the example of this pathbreaking model,
two general perspectives taken by Godunov, Friedrichs, Lax, and Boillat on symmetric hyperbolic systems of balance laws. 
\end{abstract}

\section{Introduction}
\setcounter{equation}{-1}
While the dynamics of ideal compressible fluids is governed by the 
Euler equations
\be\label{euler}
\begin{aligned}
\rho_t+\text{div}_x(\rho u)&=0\\
(\rho u)_t+\text{div}_x(\rho u\otimes u+pI)&=0\\
\mathcal E_t+\text{div}_x((\mathcal E+p)u)&=0,
\end{aligned}
\ee
(with $u\in\R^3$ the velocity, $\rho,\theta,\mathcal E=\rho e+\frac12\rho|u|^2>0$ density, temperature, total 
energy and the fluid specified through pressure 
$p=p(\rho,\theta), \partial p/\partial\rho>0,$ and internal energy 
$e=e(\rho,\theta), \partial e/\partial\theta >0$), 
viscosity and heat conduction can be accounted for by introducing 
a viscous stress tensor $\Sigma+\sigma I\in\R^{3\times 3}$ ($\Sigma$ symmetric and tracefree) 
and a heat flux vector $q$ 
and modifying \eqref{euler} as
\be\label{eulerwithstressandflux}
\begin{aligned}
\rho_t+\text{div}_x(\rho u)&=0\\
(\rho u)_t+\text{div}_x(\rho u\otimes u+pI+\blu{(\Sigma+\sigma I)})&=0\label{Euler}\\
\mathcal E_t+\text{div}_x(((\mathcal E+p)I+\blu{(\Sigma+\sigma I)})u+\rot{q})&=0.
\end{aligned}
\ee
%\newpage
Choosing, according to Navier and Stokes, the shear and bulk viscous stresses as
\begin{eqnarray*}
\Sigma&=&-\eta \ \!\mathfrak Du\qquad (SV)_{NS} \\
\sigma&=&-\zeta\ \!\mathfrak du \qquad\ (BV)_{NS}
\end{eqnarray*}
where
$\mathfrak du:=\text{div}_xu$ and 
$\mathfrak Du:=D_xu+(D_xu)^\top-\frac23(\mathfrak du) I$,
and, according to Fourier, the heat flux as 
$$
\rot{
q=-\kappa \nabla\theta,
\qquad\quad\ (HC)_F}\
$$
with $\eta,\zeta,\kappa>0$ the coefficients of shear and bulk viscosity and heat
conductivity,
turns \eqref{eulerwithstressandflux} into the well-known hyperbolic-parabolic 
Navier-Stokes-Fourier system. 

Alternatively, Maxwell and Yong\footnote{Differently from Maxwell \cite{M}, Yong
distinguished in \cite{Y} {\it different} relaxation times $\tau_1,\tau_2$ for the deviatoric 
and the scalar part of the velocity gradient. (This also occurs naturally in Ruggeri's earlier theory, of which Yong was not aware in 2014.)} 
proposed to relax the viscous 
response as 
\blu{
\begin{eqnarray}
\tau_1\dot\Sigma+\Sigma &=-\eta\ \!\mathfrak Du,\qquad\ \ \ \!\!\! (SV)_{MY}
\label{relshearvisc}
\\
\tau_2\dot\sigma+ \sigma &=-\zeta\ \!\mathfrak du,
\qquad\quad (BV)_{MY}
\label{relbulkvisc}
\end{eqnarray}}
while Cattaneo relaxed the heat flux via
\be\label{relheatcond}
\rot{\quad\tau_3\dot q+q=-\kappa\nabla\theta.\qquad\quad (HC)_{C}}
\ee
Depending on how one chooses (a) the derivative $\dot{}$, (b) the relaxation times
$\tau_1,\tau_2,\tau_3$, and (c) possible non-constant prefactors 
of $\Sigma,\sigma$, and $q$,
the combination of the equations \eqref{eulerwithstressandflux}, \eqref{relshearvisc}, \eqref{relbulkvisc},
\eqref{relheatcond} may become a hyperbolic ``relaxed'' version of the Navier-Stokes-Fourier system.

The first convincing hyperbolized Navier-Stokes-Fourier system, proposed in Ruggeri's 1983 paper \cite{R83} (cf.\ also his report \cite{R89}) corresponds to the choices 
$$
\text{(a)}\ \ \quad\qquad\qquad \dot{}\ \to\
\rho\frac{\partial}{\partial t}+\rho u^j\frac{\partial}{\partial x^j},\ \ \ \qquad\qquad
$$
$$
\text{(b)} \qquad\qquad
\tau_1\to \eta\tau_1,\ \tau_2\to\zeta\tau_2,\ \tau_3\to \kappa\tau_3,\qquad
$$
$$
\text{(c)} \qquad
\Sigma\to\tilde\Sigma=\frac\Sigma\theta,\ \sigma\to\ \tilde\sigma=\frac\sigma\theta,\ 
q\to\tilde q=\frac q{\theta^2},
$$
which turn \eqref{relshearvisc}, \eqref{relbulkvisc}, \eqref{relheatcond} into 
\begin{eqnarray*}
\tau_1\rho\left(\partial_t+u^j\partial_{x^j}\right)\tilde\Sigma+\mathfrak D u
&=&-\Sigma/\eta\ \! \qquad {(SV)_R}\\
\tau_2\rho\left(\partial_t+u^j\partial_{x^j}\right)\tilde\sigma\ \! +\ \! \mathfrak d u
&=&-\sigma/\zeta\ \qquad {(BV)_R}\\
\tau_3\rho\left(\partial_t+u^j\partial_{x^j}\right)\tilde q+\nabla\theta
&=&-q/\kappa\  \qquad{(HC)_R}.
\end{eqnarray*}
I.\ e., Ruggeri's model is given (cf.\ pp.\ 177, 179 of \cite{R83}) by equations \eqref{eulerwithstressandflux}, 
$(SV)_R$, $(BV)_R$, and $(HC)_R$:
\begin{eqnarray}\label{R83}
%\begin{aligned}
\frac{\partial\rho}{\partial t}+\text{div}_x(\rho u)&=&0\notag\\
\frac{\partial(\rho u)}{\partial t}+\text{div}_x(\rho u\otimes u +(p+\sigma)I+\Sigma)&=&0\notag\\
%
%\frac{\partial(\rho (e+|u|^2/2))}{\partial t}
%+\text{div}_x((\rho(e+|u|^2/2)+p+\sigma)I+\Sigma)u)&=&0
%\qquad\text{\bf HIER }\mathcal E
%\notag\\
%
\frac{\partial\mathcal E}{\partial t}
+\text{div}_x(((\mathcal E+p+\sigma)I+\Sigma)u+q)&=&0
%\qquad\text{\bf HIER }\mathcal E
\notag\\
\rot{\tau_1\left(\frac{\partial(\rho\tilde\Sigma)}{\partial t}+
\text{div}_x(\rho \tilde \Sigma\otimes u)\right)} 
+ \mathfrak Du&=&-\Sigma/\eta\qquad (R83)\notag\\
\rot{\tau_2\left(\frac{\partial(\rho\tilde\sigma)}{\partial t}+
\text{div}_x(\rho \tilde \sigma u)\right)} 
+ \mathfrak du&=&-\sigma/\zeta\notag\\
\rot{\tau_3\left(\frac{\partial(\rho\tilde q)}{\partial t}+\text{div}_x(\rho\tilde q \otimes u)\right)} 
+ \nabla\theta&=&-q/\chi.\notag
%\end{aligned}
\end{eqnarray}
%\newpage
Letting $\check s=\check s(\rho,\rho u,\mathcal E)$ denote the specific entropy associated with the given ideal fluid and defining  
%\be\label{Rentropy}
%s=\check s-\frac12
%\left(\tau_1\tilde\Sigma:\tilde\Sigma+\tau_2\tilde\sigma^2+\tau_3|\tilde q|^2\right),
%\ee
\be\label{defsmS} 
s=\check s-\mathcal S,
\mathcal S=
\frac12\left(\tau_1\tilde\Sigma^2+\tau_2\tilde\sigma^2+\tau_3|\tilde q|^2\right)
=\frac1{\rho^2}
\left(\frac1{2\tau_1}\bar\Sigma^2 +\frac1{2\tau_2}\bar\sigma^2+\frac1{2\tau_3}|\bar q|^2\right),
\ee
the outcome of his by now classical paper can {\it formally} be summarized as
follows.
\begin{theo}[Ruggeri \cite{R83}]
(i) With the mathematical (entropy, entropy flux) pair $(H^0,H)$, 
\be\label{H0H}
H^0=-\rho s, \quad
H=-(\rho s u + q/\theta),
\ee
every regular solution $U$ of the hyperbolic system of balance laws (R83) 
satisfies an entropy production law 
\be
%\label{elU}
\frac\partial{\partial t}\left(H^0(U)\right)
+
\sum_{j=1}^3\frac\partial{\partial x^j}\left(H^j(U)\right)
=
h(U).
\ee
This can be used to Friedrichs symmetrize the system.\\
(ii) In appropriate state variables $\Upsilon$, (R83) can even be written  
as a system which is both Friedrichs sysmmetric hyperbolic and in divergence
from.  
\end{theo}
In this didactical note, bypassing the considerable depth of Ruggeri's 
argumentation, we re-derive these two properties and highlight some advantages (R83) has over other proposals that have been made to hyperbolize the  
Navier-Stokes-Fourier equations.

{\bf Remark.} In fact, Ruggeri allowed for more general dependencies  
%of the entropy on the nonequilibrium variables 
%$
%\tilde\Sigma,\tilde\sigma,\tilde q
%$ than \eqref{defsmS},
of the specific entropy $s$ on the non-equilibrium variables 
$\tilde\Sigma,\tilde\sigma,\tilde q$, 
which leads to a wider form than what we here call (R83). 
He himself called \eqref{defsmS} an ``interesting special case'' (cf.\ Sec.\ 7 of \cite{R83}) --- quite righteously. We here stick to this case for simplicity. 
    
%%%%%%%%%%%%%%%%%%%%%%%%%%%%%%%%%%%%%%%%%%%%%%%%%%%%%%%%%%%%%%%
%%%%%%%%%%%%%%%%%%%%%%%%%%%%%%%%%%%%%%%%%%%%%%%%%%%%%%%%%%%%%%%

\section{Entropy law and Friedrichs symmetrization}

In this section, we give a direct proof of assertion (i) of Theorem 1 via straightforward calculation. 

This option rests on the following 

\begin{lemma}[Friedrichs \& Lax \cite{FL}] 
Whenever a system of balance laws
\be
\label{cl}
\frac\partial{\partial t}U
+
\sum_{j=1}^3\frac\partial{\partial x^j}\left(F^j(U)\right)
=
f(U)
\ee
entails a further scalar balance law 
\be
\label{elU}
\frac\partial{\partial t}\left(H^0(U)\right)
+
\sum_{j=1}^3\frac\partial{\partial x^j}\left(H^j(U)\right)
=
h(U)
\ee
for a convex \emph{mathematical entropy} $H^0$, 
\be\label{D2Hpositive}
D^2H^0>0,
\ee
it can be symmetrized by writing it in the (usally non-conservative) form 
\be\label{FL}
\frac{\partial^2 H^0(U)}{\partial U^2}\frac{\partial U}{\partial t}
+
\sum_{j=1}^3\frac{\partial^2 H^0(U)}{\partial U^2}\frac{\partial F^j(U)}{\partial U} 
\frac{\partial U}{\partial t}
=
\tilde f(U).
\ee
\end{lemma}
{\it Proof:}
The property that \eqref{cl} generally implies \eqref{elU} is equivalent to 
the relations
\be\label{EEF}
\frac{\partial H^0(U)}{\partial U}\frac{\partial F^j(U)}{\partial U}
=
\frac{\partial H^j(U)}{\partial U}.
\ee
and these readily imply the symmetry of \eqref{FL}. 

To show that Lemma 1 applies to (R83), we verify properties 
\eqref{D2Hpositive} and \eqref{EEF}. 

As a preparation, we recapitulate the corresponding facts for pure Euler, \eqref{euler}.
In that case, conserved quantities, flux, and (entropy, entropy flux) 
pair are given by 
$$
\check U=
\begin{pmatrix}
\rho\\
m\\
\mathcal E\\
\end{pmatrix},
\quad
\check F^j(\check U)=
\begin{pmatrix}
m_j\\
(m_j/\rho) m +pe_j\\
(\mathcal E+p)m_j/\rho\\
\end{pmatrix},
\quad
\check H^0(\check U)=-\rho \check s,\quad \check H^j(\check U)=-m_j\check s.
$$
Under the abovementioned assumptions on $e$ and $p$, the specific entropy 
$\check s$ is a strictly concave function of $v=1/\rho$ and $e$ \cite{KTh,D}, 
and this implies that 
\be 
\check D^2 H^0(\check U)>0.
\ee
From
$$
\frac{\partial \check F^j(\check U)}{\partial \check U}=\begin{pmatrix}
0&e_j^\top&0\\
-(m_j/\rho^2)m+p_\rho e_j&(m_j/\rho)I+(m/\rho)e_j^\top+e_j p_m
    &p_{\mathcal E}e_j\\
p_\rho m_j/\rho-(\mathcal E+p)m_j/\rho^2&((\mathcal E+p)/\rho)e_j^\top
+(m_j/\rho)p_m
&(1+p_{\mathcal E}) m_j/\rho
\end{pmatrix},
$$
$$
\frac{\partial\check H^0(\check U)}{\partial\check U}
=
%-(\check s+\rho \check s_\rho,\rho \check s_m,\rho \check s_{\mathcal E})
\left(\psi-\frac{|u|^2}{2\theta}, \frac u\theta,-\frac1\theta\right),
\qquad \psi=\frac{e+p/\rho}\theta-\check s,
$$
%$$\Rightarrow
%\rho \check s_m=-\frac u\theta,\rho \check s_{\mathcal E}=\frac1\theta,
%\rho \check s_\rho=-\psi-\check s+\frac{|u|^2/2}\theta=(-(e+p/\rho)+|u|^2/2)/\theta
%$$
and
$$
\frac{\partial\check H^j(\check U)}{\partial\check U}
=
%-(m_j\check s_\rho,\check se_j+m_j\check s_m,m_j\check s_{\mathcal E})=
\left(((e+p/\rho)-|u|^2/2)\frac{u_j}\theta,
-\check se_j+u_j\frac u\theta,
-\frac{u_j}\theta\right)
$$
\iffalse
$$
\partial\check H^0(\check U)*\text{erste Spalte}
= 
\frac{u_j}\theta\left(\frac{\mathcal E+p}\rho-|u|^2\right)
= 
\frac{u_j}\theta\left(e+p/\rho-|u|^2/2\right) \qquad{\bf GOOD!!!}
$$
$$
\partial\check H^0(\check U)*\text{zweite Spalte}
=
e_j^{\top}(\psi-\frac{|u|^2/2}\theta+|u|^2/\theta-(e+p/\rho)/\theta)+u_ju/\theta
=(-\check se_j+u_j\frac u\theta),
\qquad{\bf GOOD!!!}
$$
$$
\partial\check H^0(\check U)*\text{dritte Spalte}
=-\frac{u_j}\theta\qquad{\bf GOOD!!!}
$$
\fi
one easily confirms
\be
\frac{\partial\check H^0(\check U)}{\partial\check U}
\frac{\partial\check F^j(\check U)}{\partial\check U}
=
\frac{\partial\check H^j(\check U)}{\partial\check U}. 
\ee
Turning to (R83), we investigate $H^0,H^j$ as defined in \eqref{H0H}, i.e.,
$$
\begin{aligned}
H^0(U)&={\check H}^0(\check U)+\frac1\rho
\left(\frac1{2\tau_1}\bar\Sigma^2 +\frac1{2\tau_2}\bar\sigma^2+\frac1{2\tau_3}|\bar q|^2\right)\qquad\quad\\
H^j(U)&={\check H}^j(\check U)+\frac{m^j}{\rho^2}
\left(\frac1{2\tau_1}\bar\Sigma^2 +\frac1{2\tau_2}\bar\sigma^2+\frac1{2\tau_3}|\bar q|^2\right)-\frac\theta{\tau_3\rho}{\bar q^j}
\end{aligned}
$$
with
$$
U=(\check U,\bar\Sigma,\bar\sigma,\bar q),\quad
\bar\Sigma=\tau_1\rho\tilde\Sigma=\frac{\tau_1\rho}\theta\Sigma,\
\bar\sigma=\tau_2\rho\tilde\sigma=\frac{\tau_2\rho}\theta\sigma,\
\bar q=\tau_3\rho\tilde q=\frac{\tau_3\rho}{\theta^2}q.
$$
We first observe that 
$$
\begin{aligned}
D^2H^0(U)&=(D^2\check H^0(\check U)\otimes 0)\\
+&
\begin{pmatrix}
(\rho^{-3}\left(\frac1{\tau_1}\bar\Sigma^2 +\frac1{\tau_2}\bar\sigma^2+\frac1{\tau_3}|\bar q|^2\right)&0&0
&-\rho^{-2}\frac1\tau_1\bar \Sigma 
&-\rho^{-2}\frac1\tau_2\bar \sigma
&-\rho^{-2}\frac1\tau_3\bar q^\top \\
0&0&0&0&0&0\\
0&0&0&0&0&0\\
-\rho^{-2}\frac1\tau_1\bar \Sigma&0&0&\rho^{-1}\frac1\tau_1I&0&0\\ 
-\rho^{-2}\frac1\tau_2\bar \sigma&0&0&0&  \rho^{-1}\frac1\tau_1I&0   \\
-\rho^{-2}\frac1\tau_3\bar q &0&0&0&0&\rho^{-1}\frac1\tau_1I
\end{pmatrix}>0
\end{aligned}
$$
and compute
\begin{eqnarray}
\frac{\partial H^0(U)}{\partial  U}
%=-(\check s+\rho \check s_\rho,\rho \check s_m,\rho \check s_{\mathcal E},...)+...
&=&\left(\psi-\frac{|u|^2/2}\theta-\mathcal S, \frac u\theta,-\frac1\theta,
\tilde\Sigma,\tilde\sigma,\tilde q\right)\label{DH0}
\\
\frac{\partial H^j(U)}{\partial U}
%=-(m_j\check s_\rho,\check se_j+m_j\check s_m,m_j\check s_{\mathcal E},...)+X
&=&
\left(((e+p/\rho)-|u|^2/2)\frac{u_j}\theta,
-\check se_j+u_j\frac u\theta,
-\frac{u_j}\theta\right)
\notag\\
&+&\left(-2u^j\mathcal S+\frac\theta{\tau_3\rho^2}\bar q^j,
\mathcal Se_j^\top-\frac{\theta_m}{\tau_3\rho}\bar q^j             , 
-\frac{\theta_{\mathcal E}}{\tau_3\rho}\bar q^j,
\bar\Sigma u^j,\bar\sigma u^j,\bar qu^j-\frac\theta{\tau_3\rho}e_j)\right).
\label{DHj}
\end{eqnarray}
with $\mathcal S$ as defined in \eqref{defsmS}. 
\goodbreak

Then we consider 
$$
U=
\begin{pmatrix}
\rho\\
m_a\\
\mathcal E\\
\bar\Sigma_{kl}\\
\bar\sigma\\
\bar q_a
\end{pmatrix},
\quad
F^j(U)
=
\begin{pmatrix}
m^j\\
m^j m_a/\rho+p\delta^j_a+(\Sigma+\sigma I)^j_a   \\
(\mathcal E+p)m^j/\rho+((\Sigma+\sigma I)m/\rho)^j+q^j\\
\bar\Sigma_{kl}u^j+C^{ij}_{kl}u_i\\
\bar\sigma u^j+u^j\\
u^j\bar q_a +\theta \delta^j_a\\
\end{pmatrix}=\hat F^j(U)+\tilde F^j(U)=
$$
$$
%\text{with}\quad \hat F^j(U)=
\begin{pmatrix}
m^j\\
m^jm_a/\rho +p\delta^j_a \\
(\mathcal E+p)m^j/\rho\\
0\\
0\\
0
\end{pmatrix}
+
%\tilde F^j(U)=
\left(
\begin{pmatrix}
0\\
(\theta/(\tau_1\rho))\bar\Sigma_a^j\\  
(((\theta/(\tau_1\rho^2))\bar\Sigma m)^j)\\
(1/\rho)(\bar\Sigma_{kl}m^j+C^{ij}_{kl}m_i)\\
0\\                    
0\\                     
\end{pmatrix}
+
\begin{pmatrix}
0\\
(\theta/(\tau_2\rho))\bar\sigma \delta^j_a\\
(\theta/(\tau_2\rho^2))\bar\sigma m^j\\ 
0\\
(1/\rho)(\bar\sigma m^j+m^j)\\
0
\end{pmatrix}
+
\begin{pmatrix}
0\\
0\\   
(\theta^2/(\tau_3\rho))\bar q^j \\
0\\
0\\
\bar q_a m^j/\rho+\theta \delta_a^j
\end{pmatrix}\right),
$$
where 
\be\label{C}
C^{ijkl}:=\frac12\left(\delta^{ik}\delta^{jl}
+\delta^{il}\delta^{jk}\right)-\frac23\delta^{kl}\delta^{ij}.
\ee 
As  $\partial\hat F^j(U)/{\partial U}$ is given by 
$$
\begin{pmatrix}
{\blu 0}&\blu{\delta^j_b}&\blu{0}&\quad 0\quad &\quad 0\quad &\quad 0\quad \\
\blu{-(m^jm_a/\rho^2)+p_\rho\delta^j_a}&\blu{(m^j/\rho)\delta_{ab}
+(m_a/\rho)\delta^j_b+\delta^j_a p_{m_b}}
    &\blu{p_{\mathcal E}\delta^j_a}&0&0&0\\
\blu{p_\rho m^j/\rho-pm^j/\rho^2}&\blu{((\mathcal E+p)/\rho)\delta^j_b}&\blu{(1+p_{\mathcal E}) m_j/\rho}&0&0&0\\
0&0&0&0&0&0\\
0&0&0&0&0&0\\
0&0&0&0&0&0
\end{pmatrix},
$$
we have on the one hand 
\be\label{DH0DhatFj}
\frac{\partial H^0(U)}{\partial U}
\frac{\partial \hat F^j(U)}{\partial U}=
(0,-\mathcal S \delta^j_b,0,0,0,0).
\ee
On the other hand,
$$
\frac{\partial \tilde F^j(U)}{\partial(\rho,m,\mathcal E)}=
$$
$$
\!\!\!\!\!\!\!\!\!\!\!\!\!\!\!\!\!\!\!\!
\begin{pmatrix}
0&0&0\\
(\frac\theta{\tau_1\rho})_\rho\bar\Sigma^j_a+
(\frac\theta{\tau_2\rho})_\rho\bar\sigma\delta^j_a
&
\frac{\theta_{m_b}}{\tau_1\rho}\bar\Sigma^j_a+
\frac{\theta_{m_b}}{\tau_2\rho}\bar\sigma\delta^j_a
&
\frac{\theta_{\mathcal E}}{\tau_1\rho}\bar\Sigma^j_a+
\frac{\theta_{\mathcal E}}{\tau_2\rho}\bar\sigma\delta^j_a
%&*&\frac\theta{\tau_2\rho}&0
\\
(\frac{\theta}{\tau_2\rho^2})_\rho\bar\Sigma^{ij} m_i
+(\frac{\theta}{\tau_2\rho^2})_\rho\bar\sigma m^j
+\left(\frac{\theta^2}{\tau_3\rho}\right)_\rho\bar q^j %+\frac{2\theta\theta_\rho}{\tau_3\rho}\bar q
&
\frac{\theta\delta_{ib}+m_i\theta_{m_b}}{\tau_2\rho^2}\bar\Sigma^{ij}
+\frac{\theta\delta^j_b+m^j\theta_{m_b}}{\tau_2\rho^2}\bar\sigma
+2\frac{\theta\theta_{m_b}}{\tau_3\rho}\bar q^j
& 
\frac{\theta_{\mathcal E}}{\tau_1\rho^2}\bar\Sigma^{ij}m_i
+\frac{\theta_{\mathcal E}}{\tau_2\rho^2}m^j\bar\sigma
+2\frac{\theta\theta_{\mathcal E}}{\tau_3\rho}\bar q^j
%&*&\frac\theta{\tau_2\rho^2}m&\frac{\theta^2}{\tau_3\rho}  
\\
 -(1/\rho^2)(\bar\Sigma_{kl}m^j+C^{ij}_{kl}m_i)
&(1/\rho)(\bar\Sigma_{kl}\delta^j_b+C^{ij}_{kl}\delta_{ib})
&0       %(1/\rho)(\bar\Sigma_{kl}m^j+C^{ij}_{kl}m_i)
\\
-\frac{m^j}{\rho^2}(\bar\sigma+1)&\frac1\rho(\bar\sigma+1)\delta^j_b&0\\
-\frac{\bar q_am^j}{\rho^2}+\theta_\rho\delta^j_a
&\frac{\bar q_a}\rho\delta^j_b+\delta^j_a\theta_{m_b}&\theta_{\mathcal E}\delta^j_a
\end{pmatrix}
$$
and %\vskip .5cm
$$
\frac{\partial \tilde F^j(U)}{\partial(\bar\Sigma,\bar\sigma,\bar q)}=
$$
$$
\begin{pmatrix}
0&0&0\\
(\theta/(\tau_1\rho))\partial\bar\Sigma_a^j/\partial\bar\Sigma_{rs} &\frac\theta{\tau_2\rho}\delta^j_a&0\\
(((\theta/(\tau_1\rho^2))(\partial \bar\Sigma^{ij}/\partial\bar\Sigma_{rs})m_i &\frac\theta{\tau_2\rho^2}m^j&\frac{\theta^2}{\tau_3\rho}\delta^j_b  \\
(1/\rho)(\partial\bar\Sigma_{kl}/\partial\bar\Sigma_{rs})m^j  &0&0&\\
%-\frac{m^j}{\rho^2}(\bar\sigma+1)&\frac1\rho(\bar\sigma+1)&0&
0&\frac{m^j}\rho&0\\
%-\frac{\bar qm}{\rho^2}+\theta_\rho&\frac{\bar q^j}\rho+\theta_m&\theta_{\mathcal E}
0&
0&\frac{m^j}\rho\delta_{ab}
\end{pmatrix}
$$
yield 
%$$
%\frac{\partial H^0(U)}{\partial  U}
%=
%\left(\psi-\frac{|u|^2/2}\theta-\mathcal S, \frac{u^a}\theta,-\frac1\theta,
%\tilde\Sigma^{kl},\tilde\sigma,\tilde q^a\right)
%$$
\be\label{DH0DtildeFj}
\frac{\partial H^0(U)}{\partial U}
\frac{\partial \tilde F^j(U)}{\partial U}
=
(-2\mathcal Su^j-\left(\frac\theta{\tau_3\rho}\right)_\rho\bar q^j,
2\mathcal S\delta^j_b-\frac1{\tau_3\rho}\bar q^j\theta_{m_b},
-\theta_{\mathcal E}\tilde q^j,
\tilde\Sigma_{rs}u^j,
\tilde\sigma u^j,
\tilde q_b u^j-\frac{\theta^2}{\tau_3\rho}\delta^j_b).\quad
\ee
\iffalse
mit 
$$
\begin{aligned}
*1=& 
-\frac{\delta_{ib}}{\tau_2\rho^2}\bar\Sigma^{ij}
-\frac{\delta^j_b}{\tau_2\rho^2}\bar\sigma
-2\frac{\theta_{m_b}}{\tau_3\rho}\bar q^j\\
&+\tilde\Sigma^{kl}
(1/\rho)(\bar\Sigma_{kl}\delta^j_b+C^{ij}_{kl}\delta_{ib})
+\tilde\sigma*\frac1\rho(\bar\sigma+1)\delta^j_b
+\tilde q^a*(\frac{\bar q_a}\rho\delta^j_b+\delta^j_a\theta_{m_b})\\
=&2\mathcal S-\frac1{\tau_3\rho}\bar q^j\theta_{m_b}
\end{aligned}
$$
und $*2=\tilde\Sigma^{kl}(\partial\bar\Sigma_{kl}/\partial\bar\Sigma_{rs})u^j$.
%
Sollte sowas geben wie (1D:)
$$
\frac{\partial H^0(U)}{\partial U}
\frac{\partial \tilde F^j(U)}{\partial U}=
(-2u\mathcal S-\left(\frac\theta{\tau_3\rho}\right)_\rho\bar q,
\mathcal -\frac{\theta_m}{\tau_3\rho}\bar q-\frac{\theta_{\mathcal E}\bar q}{\tau_3\rho},*,\tilde\sigma u,\tilde  q u-\frac\theta{\tau_3\rho}).
$$
\fi
Equations \eqref{DH0DhatFj},\eqref{DH0DtildeFj} and \eqref{DHj} indeed imply
$$
\frac{\partial H^0(U)}{\partial U}\frac{\partial F^j(U)}{\partial U}
=
\frac{\partial H^j(U)}{\partial U}. 
$$

\section{Symmetric conservative form and discussion}
In this section we first recall the formal argument for assertion (ii) of Theorem 1.
It rests on   

\begin{lemma}[Godunov \cite{G}, Boillat \cite{Ba}] 
(i) Any system of balance laws of the form 
\be
\label{GB}
\frac\partial{\partial t}\left(\frac{\partial G^0(\Upsilon)}{\partial \Upsilon}\right)
+
\sum_{j=1}^3\frac\partial{\partial x^j}
\left(\frac{\partial G^j(\Upsilon)}{\partial \Upsilon}\right)
=
g(\Upsilon)
\ee
with $D^2G^0>0$
can be written in the form \eqref{cl} with 
$U=\partial G^0(\Upsilon)/\partial\Upsilon$ and entails 
a scalar balance law \eqref{elU}.\\
(ii) Whenever a system of balance laws
\eqref{cl} entails a further scalar balance law 
\eqref{elU} for a convex \emph{mathematical entropy} $H^0$, $D^2H^0>0$, 
it can be symmetrized by writing it in the conservative form \eqref{GB}
with $\Upsilon=\partial H^0(U)/\partial U$ and $D^2G^0>0$.
\end{lemma}

\begin{proof}
One takes $G^0$ and $H^0$ as Legendre conjugates, with $\Upsilon$ and $U$ as 
associated dual variables,
\be\label{Legendre} 
H^0(U)+G^0(\Upsilon)=\langle U,\Upsilon\rangle.
\ee
and $H^j,G^j$ related via
$$
\quad\ \ H^j(U)+G^j(\Upsilon)=\langle f^j(U),\Upsilon\rangle
$$ 
with $f^j$ known from the assumptions of (ii) or, 
under the assumptions of (i), from the relation 
$$
f^j(U)=\frac{\partial G^j(\Upsilon)}{\partial \Upsilon},
$$  
that thus of course holds in either case.
\end{proof}
In view (ii) of Lemma 2, assertion (ii) of Theorem 1 is a direct corollary of its assertion (i). 
\goodbreak

{\bf However}, the achievement of Godunov, Friedrichs, Lax, and Boillat
lies not in the a posteriori 
straightfoward formal arguments presented here as
proofs of Lemmata 1 and 2. It lies in the identifcation 
of their fundmental role in continuum mechanics: This situation occurs notably in 
fluid dynamics, electrodynamics, and elasticity \cite{D} as well as, e.\ g.,  magnetohydrodynamics \cite{GMHD}.

{\bf Similarly}, Ruggeri's achievement is not captured in the 
formal assertion of Theorem 1, but lies in the ingenious ideas to
\begin{itemize}
\item 
extend the description of the fluid's local state by including the non-equilibrium
quantities $\Sigma,\sigma,q$ as state variables,
\item  modify the physical entropy as referring to $\Sigma,\sigma,q$ as in \eqref{defsmS}, and  
\item identify %, for viscous, heat conductive fluids, 
convincing balance laws of the form \eqref{cl} / \eqref{GB} that are consistent 
in the sense of Theorem 1 with an entropy production law \eqref{elU} for the pair
$(H^0,H)$ defined in \eqref{H0H}.
\end{itemize}
{\bf Misleadingly} (for the sake of didactical simplification), the present note has 
taken a shortcut which hides that Ruggeri obtained the key insights 
exactly {\it via} 
identification and use of the concrete Godunov-Boillat variables and potentials. 
The latter are (cf.\ \cite{R83} and here \eqref{DH0})
\be\label{Upsconcrete}
\Upsilon=(\tilde\psi,\tilde u,\tilde\theta,\tilde\Sigma,\tilde q)\quad\text{with }
\tilde\psi=\psi-\frac{|u|^2}{2\theta}-\mathcal S,
\tilde u=\frac u\theta,\tilde\theta=-\frac1\theta,
\ee
\par
\vskip -.7cm
and  
\par
\vskip -1.3cm
\be\label{Galphaconcrete} 
G^0(\Upsilon)=\frac p\theta,\quad 
G^j(\Upsilon)=\frac1\theta((pI+\Sigma+\sigma I)u)^j+\frac{q^j}\theta.
\ee
Applying the thermodynamic relation
$$
dp=\frac{\rho e+p}\theta  d\theta+\rho\theta d\psi
$$
to 
$$
p=\hat p(\theta,\psi)=\hat p\left(-1/\tilde\theta,
\tilde\psi-\frac{|\tilde u|^2}{2\tilde\theta}
+\mathcal S(\tilde\Sigma,\tilde\sigma,\tilde q)\right),
$$
we here only reconfirm that 
$$
\begin{aligned}
\frac{\partial G^0}{\partial\tilde\psi}&=\frac{\hat p_\psi}\theta&=&\ \rho  
\\
\frac{\partial G^0}{\partial\tilde u_m}&=\hat p_\psi\tilde u^m&=&\ \rho u^m
\\
\frac{\partial G^0}{\partial\tilde\theta}
&=-\hat p+\theta\hat p_\theta+\frac12 \hat p_\psi \theta|\tilde u|^2
&=&\ \mathcal E 
\\
\frac{\partial G^0}{\partial\tilde\Sigma_{kl}}
&=\frac{\hat p_\psi}\theta\frac{\partial \Psi}{\partial\tilde\Sigma_{kl}}
&=&\ \tau_1\rho\frac{\Sigma^{kl}}\theta
\\
\frac{\partial G^0}{\partial\tilde\sigma}
&=\frac{\hat p_\psi}\theta\frac{\partial \Psi}{\partial\tilde\sigma}
&=&\ \tau_2\rho\frac\sigma\theta
\\
\frac{\partial G^0}{\partial\tilde q_m}
&=\frac{\hat p_\psi}\theta\frac{\partial \Psi}{\partial\tilde q_m}
&=&\ \tau_3\rho \frac{q^m}{\theta^2}
\end{aligned}
$$
and
$$
\begin{aligned}
\frac{\partial G^j}{\partial\tilde\psi}&=\hat p_\psi\tilde u^j&=&\ \rho u^j  
\\
\frac{\partial G^j}{\partial\tilde u_m}&
=
\hat p_\psi\theta \tilde u^m \tilde u^j
+(\hat p+\theta\tilde\sigma)\delta^{mj}+\theta\tilde\Sigma^{mj}
&=&\ \rho u^mu^j+(p+\sigma)\delta^{mj}+\Sigma^{mj}
\\
\frac{\partial G^j}{\partial\tilde\theta}&
=
\theta^2\left(\left(\left(\hat p_\theta+\frac12\hat p_\psi\theta |\tilde u|^2\right)\I
+(\tilde\Sigma+\tilde\sigma\I)\right)\tilde u
+\tilde q\right)^j&=&\ (((\mathcal E+p)I+(\Sigma+\sigma I))u+q)^j
\\
\frac{\partial G^j}{\partial\tilde\Sigma_{kl}}&=
\theta\left(C^{ijkl}\tilde u_i+\frac{\hat p_\psi}\theta
\frac{\partial \Psi}{\partial\tilde\Sigma_{kl}}
\tilde u^j\right)
&=&\ \tau_1\rho\frac{\Sigma^{kl}}\theta u^j+C^{ijkl}u_i 
\\
\frac{\partial G^j}{\partial\tilde\sigma}&=
\theta\left(1+\frac{\hat p_\psi}\theta\frac{\partial \Psi}{\partial\tilde\sigma}\right)\tilde u^j  
&=&\ \tau_2\rho\frac\sigma\theta u^j + u^j
\\
\frac{\partial G^j}{\partial\tilde q_m}&    
=\theta\left.(\delta^{mj}+\frac{\hat p_\psi}\theta\frac{\partial \Psi}{\partial\tilde q_m}\tilde u^j\right)
&=&\ \tau_3\rho\frac{q^m}{\theta^2}u^j+\theta \delta^{mj};
\end{aligned}
$$
i.e., \eqref{GB} with \eqref{Galphaconcrete},\eqref{Upsconcrete} is, of course,  
identical with the equations displayed as (R83) in {Sec.\ 1.}

{\bf Principal advantages} of Ruggeri's model lie not only in its solid continuum 
mechanical justification.  In contrast  
to non-conservative models, like e.\ g.\ those proposed in \cite{HR20,HR24}, the 
divergence form of (R83) allows for continuation by weak solutions with shock waves once singularities have formed (as they do, cf.\ \cite{Ba,F23,HR24}) 
and, like the later more advanced models of Rational Extended Thermodynamics \cite{MR,RS}, 
(R83) is also readily amenable to Kawashima theory \cite{KTh,UKS,KY,F22,FZ}.

\newpage

\end{document}